\documentclass[conference]{IEEEtran}
\IEEEoverridecommandlockouts
\usepackage{cite}
\usepackage{amsmath,amssymb,amsfonts}
\usepackage{algorithmic}
\usepackage{graphicx}
\usepackage{textcomp}
\usepackage{xcolor}
\usepackage{bm}
\usepackage{comment}

\usepackage[hidelinks]{hyperref}

\newcommand{\publicationyear}{2026}
\newcommand{\publicationvenue}{2026 IEEE 50th Annual Computers, Software, and Applications Conference (COMPSAC)}
\newcommand{\publicationdoi}{10.1109/COMPSAC69091.2026.00405}

\newcommand{\ieeecopyrightnotice}{%
  \textcopyright~\publicationyear\ IEEE.
  Personal use of this material is permitted.
}

\newcommand{\aamnotice}{%
  This is the author's accepted manuscript
  of a paper published in \publicationvenue.
  The final published version is available at
  \url{https://doi.org/\publicationdoi}.
}

\newcommand{\arxivnotice}{%
  \parbox{0.95\textwidth}{%
    \normalfont\footnotesize
    \raggedright
    \aamnotice
    \par\smallskip
    \ieeecopyrightnotice
  }%
}

\hypersetup{
  pdftitle={A Fretting Position Estimation System using Audio Guided Guitar Performance Video Analysis},
  pdfauthor={
    Yuki Nakayama, Hayato Tomisu, Tomoki Yosihisa, Shota Morita, Hiroyasu Matsushima
  }
}

\makeatletter
\newcommand{\linebreakand}{%
  \end{@IEEEauthorhalign}
  \hfill\mbox{}\par
  \mbox{}\hfill\begin{@IEEEauthorhalign}
}
\makeatother

\def\BibTeX{{\rm B\kern-.05em{\sc i\kern-.025em b}\kern-.08em
    T\kern-.1667em\lower.7ex\hbox{E}\kern-.125emX}}
\begin{document}

\title{
    \arxivnotice
    \\[2ex]
    A Fretting Position Estimation System using Audio Guided Guitar Performance Video Analysis
}

\author{
  \IEEEauthorblockN{Yuki Nakayama}
  \IEEEauthorblockA{\textit{Shiga University, Japan} \\
  s5023172@st.shiga-u.ac.jp}
  \and
  \IEEEauthorblockN{Hayato Tomisu}
  \IEEEauthorblockA{\textit{Shiga University, Japan} \\
  tomisu@ieee.org}
  \and
  \IEEEauthorblockN{Tomoki Yoshihisa}
  \IEEEauthorblockA{\textit{Shiga University, Japan} \\
  yoshihisa@biwako.shiga-u.ac.jp}
  \linebreakand
  \IEEEauthorblockN{Shota Morita}
  \IEEEauthorblockA{\textit{Shiga University, Japan} \\
  shota.morita@gmail.com}
  \and
  \IEEEauthorblockN{Hiroyasu Matsushima}
  \IEEEauthorblockA{\textit{Shiga University, Japan} \\
  hiroyasu-matsushima@biwako.shiga-u.ac.jp}
}

\maketitle

\begin{abstract}
Musical instrument practice is a common form of creative leisure and self-development, leading well-being.
To enrich people's lives by supporting practice, this paper presents a fretting-position estimation method for online guitar videos, where inferring fingering without explicit tablature.
The method localizes playing events via audio, constructs a geometric model of the fretboard region, extracts hand landmarks, and maps possible contact points to fret wires.
To estimate the pressed fret, the system first evaluates a representative point for each finger to achieve optimal accuracy based on prior study.
If this initial point fails to identify the fret, the system adaptively searches for alternative points based on the finger's position in previous frames.
Finally, temporal smoothing and event-level fusion produce one stable fret estimate for each visible finger.
In an evaluation on 43 annotated events with 146 finger instances, the proposed method achieved 0.918 accuracy, 0.993 coverage, 0.076 mean absolute fret error, and 0.744 event exact match.
In conclusion, these results demonstrate that audio-guided localization, temporal fusion, and adaptive fallback stabilize fretting-position estimation.
\end{abstract}

\begin{IEEEkeywords}
guitar performance analysis, fretting estimation, image processing, object detection, pose estimation
\end{IEEEkeywords}

\section{Introduction}
Musical instrument practice is a common form of creative leisure and self-development, and active engagement with music has been discussed in relation to personal and social well-being \cite{Hallam2010Power}.
For these benefits to be realized in daily life, learners need sustained practice and understandable feedback, not only access to musical content.
Online guitar learning often relies on performance videos, tutorial clips, and play-through recordings available on video platforms.
Learners use these videos to learn pieces, inspect fingering, and compare their own playing with reference performances \cite{b1}.
However, many such videos do not provide tablature (TAB), a guitar notation that indicates which string and fret to press, or explicit fingering annotations.
As a result, learners must infer left-hand actions from appearance alone.
This process requires repeated visual inspection, even for experienced players, and is particularly difficult for beginners because similar hand shapes can correspond to different fret positions.

A similar requirement appears in remote and extended reality (XR)-based guitar instruction.
A markerless feedback module is easier to deploy when using ordinary videos or standard cameras without sensors \cite{b2}.
Furthermore, the output must be interpretable: learners and teachers need per-finger fret information rather than opaque chord labels.
Consequently, a markerless multimodal module is highly effective for low-setup self-study and learning system.
At a societal level, commodity-camera systems can broaden access to educational resources.
Previous automated guitar analysis spans three categories: audio-based chord or tablature estimation \cite{b3}, vision-based chord recognition \cite{b4}, and multimodal tablature generation \cite{b5}.
However, these methods generally fail to provide markerless, per-finger fretting position estimates that allow the detailed inspection of hand placement.
To address this gap, this study presents an audio-guided, markerless framework for per-finger fret estimation from ordinary video.
The method detects the first fret, twelfth fret, and hand region to construct a fretboard geometry model.
It then extracts hand landmarks and assigns fret positions by matching landmark-derived candidates to interpolated fret wires.
To handle barre chords—where one finger presses multiple strings—the system explicitly detects barre-like postures and adapts the candidate search.


This study makes three contributions.
First, it formulates learner-facing fret estimation from guitar performance video as an event-level estimation problem rather than chord-label classification.
Second, it introduces an audio-guided visual method that combines fretboard modeling, hand-landmark extraction, representative-point selection, and event-level fusion.
Third, it compares fixed, adaptive, and hierarchical representative-point strategies and analyzes how event-level fusion improves the stability of per-finger fret estimation.

The rest of this paper is organized as follows.
Section \ref{sec:related} reviews related work.
Section \ref{sec:method}  describes the proposed method.
Section \ref{sec:eval} presents the implementation details, the evaluation protocol, and the results.
Section \ref{sec:discussion} discusses the findings.
Section \ref{sec:conclusion} concludes.

\section{Related Work}
\label{sec:related}
This section reviews previous work on guitar chord estimation and tablature generation from audio, visual, symbolic, and multimodal inputs, and then positions the present study.

\subsection{Audio-Based Approaches}

Audio-based tablature estimation has been studied with convolutional models. Wiggins and Kim proposed TabCNN, which estimates guitar tablature directly from performed audio, and evaluated it on GuitarSet \cite{Wiggins2019TabCNN,Xi2018GuitarSet}. Their method reported strong pitch-detection performance, but exact note-level recognition remained difficult. Humphrey and Bello generated chord tablature from audio with a deep learning model, but reported frequent confusion among chords with similar pitch content \cite{b3}. Yazawa et al. combined multiple-pitch estimation with dynamic programming to generate tablature that accounts for the player's proficiency \cite{Yazawa2014Proficiency}. Their method balances acoustic fidelity and ease of fingering, but it still relies solely on audio.

\subsection{Vision-Based Approaches}

Vision-based methods estimate chords from hand shape or fretboard appearance. Kerdvibulvech and Saito proposed a real-time chord recognition system for beginners using stereo cameras \cite{Kerdvibulvech2007Stereo}. They reported more than 75\% accuracy for 12 of 15 chord types, but the method requires markers and can misclassify chords with similar hand shapes. Ooaku et al. recognized finger patterns in guitar performance videos and used machine learning to classify chords \cite{Ooaku2018FingerPatterns}. Their classifier achieved about 90\% accuracy for three chords, but about 70\% for five chords, indicating that performance drops as the number of target chord classes increases. Tran et al. used the EgoHands dataset \cite{Bambach2015EgoHands} and MobileNetV2 \cite{Sandler2018MobileNetV2} to extract hand regions, and then fine-tuned ResNet18 or GoogLeNet to classify five chords: C, D, Em, F, and G \cite{Tran2019VisualChord}. Although they reported high accuracy on their test data, they also observed weak generalization to unseen images. Kristian et al. used visual information from the fretboard region to recognize chords \cite{Kristian2024Advancing}. Their method is sensitive to camera angle and lighting conditions, and it remains difficult to visually distinguish similar shapes, such as barre chords.

\subsection{Other Input Modalities and Multimodal Approaches}

Edwards et al. inferred guitar tablature from MIDI alone \cite{Edwards2024MidiToTab}. Their method uses a BART model pretrained on DadaGP \cite{Sarmento2021DadaGP} and estimates playable tablature without explicit physical constraints.


Multimodal methods combine visual and audio cues to reduce ambiguity. P\'erez-Carrillo et al. combined motion capture, audio analysis, and score information \cite{PerezCarrillo2016Multimodal}. Their method estimates distances between finger markers and strings and frets using three-dimensional geometric computations, and matches note onsets to score pitches. It achieved high accuracy for left-hand fretting and played-string estimation, but right-hand picking remained difficult because of severe finger overlap, and the method requires markers. Ghaleb et al. combined real-time fret detection with audio analysis by mapping Fourier-based fundamental frequency estimates to a note-frequency list \cite{b5}. Their method identifies played notes from video and audio, but it remains sensitive to finger occlusion and rapid note transitions.

\subsection{Position of This Study}
Most of the studies above formulate the task as the classification of a fixed set of chords. This formulation makes it difficult to distinguish similar hand shapes and does not generalize well beyond the chord classes seen during training. 

In contrast, this study estimates the fret pressed by each visible finger rather than classifying a chord label.
Because the method uses geometric relationships between detected fingers and fret wires, it is designed to handle similar hand shapes and fingering patterns outside a fixed chord vocabulary.

A preliminary version of fret-position estimation from guitar performance video was presented in \cite{nakayama2025dcc}. That study applied machine learning to estimate fretting positions on a per-frame basis but did not incorporate audio-guided event localization or event-level temporal fusion.

The present study extends that work by introducing audio-guided event windowing, confidence-aware temporal smoothing, hierarchical representative-point selection, and event-level fusion to improve estimation stability.
This formulation raises two technical problems in performance video.
The first is event selection: the frame to be evaluated is not obvious during natural performance.
The second is estimation instability: even after a plausible frame is chosen, small changes in finger pose, motion blur, and landmark jitter can change the estimated fret.

\section{Proposed Method}
\label{sec:method}
This section describes the proposed method for event-level fretting-position estimation from guitar-performance video.
The system is designed for low-burden and interpretable learning support: it uses the original audio and video, avoids markers and instrument-mounted sensors, and returns symbolic per-finger fret estimates.
The audio branch localizes likely playing events, and the visual branch estimates fret positions within the resulting event windows.
The method combines fixed representative-point priors, adaptive fallback search, and event-level fusion.

\subsection{Method Overview}
\label{subsec:overview}
\begin{figure*}[t]
\centering
\includegraphics[width=0.9\textwidth]{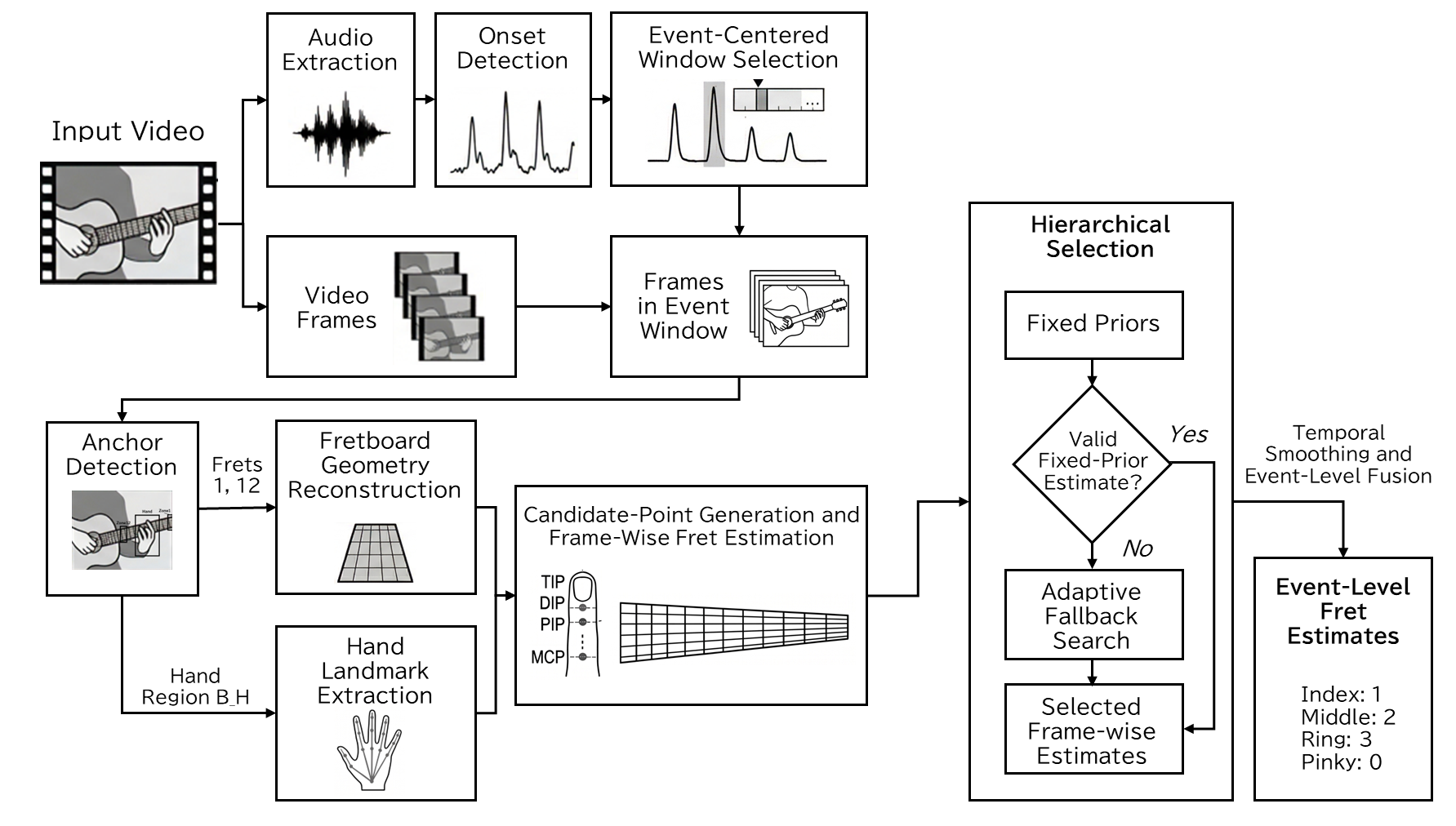}
\caption{Audio-guided hierarchical hybrid pipeline.}
\label{fig:method_overview}
\end{figure*}

Figure \ref{fig:method_overview} shows the processing flow.
The audio branch detects strumming-related events and defines event-centered frame windows.
Within each window, the visual branch detects fretboard anchors, constructs fretboard geometry, extracts hand landmarks, and estimates candidate frets.
The method uses fixed priors for index, middle, ring, and pinky as the default representative points.
Adaptive search is used only when the fixed-prior branch does not produce a valid estimate.
The selected frame-wise estimates are then smoothed and fused into one fret estimate for each visible finger in each event.

In Fig. \ref{fig:method_overview}, the fixed-prior branch is evaluated first.
If it produces at least one valid estimate inside the event window, the corresponding frame-wise estimates are selected.
Otherwise, the method uses adaptive fallback search.
The selected frame-wise estimates are then passed to temporal smoothing and event-level fusion.

\subsection{Audio-Guided Event Localization}
\label{subsec:audio}

The input video is separated into image frames and an audio track.
The audio is resampled to a fixed sampling rate, and an onset-strength envelope is computed using a spectral-flux-based measure.
Candidate strumming-event times are obtained by peak-picking the envelope with librosa's \texttt{onset\_detect} function (relative threshold $\delta = 0.2$, wait $= 1$ [frame]); adjacent peaks closer than a minimum temporal interval are suppressed to avoid duplicated detections within a single strumming action.
For each detected event time $\tau_m$, an event-centered frame window $W_m$ is defined as the set of frames whose timestamps fall within $\pm\Delta$ of $\tau_m$.
The audio branch is used only to define time regions likely to contain the fretting configuration associated with each strumming event; it does not infer chords from sound.

\subsection{Frame-Wise Visual Fret Estimation}
\label{subsec:visual}
For each frame in $W_m$, the visual branch estimates fret candidates for the visible fingers.
It consists of anchor detection, fretboard geometry construction, hand-landmark extraction, candidate-point generation, frame-wise fret estimation, and invalid-point masking for event-level aggregation.

\subsubsection{Anchor detection and fretboard geometry construction}

An object detector localizes three regions in each frame: the first fret ($B_1$), the twelfth fret ($B_{12}$), and the hand region ($B_H$).
The method uses $B_1$ and $B_{12}$ as geometric anchors to construct the visible fretboard as a trapezoidal polygon $P$, whose lower boundary is extended by fixed pixel offsets (40 [px] on the left side and 90 [px] on the right side along the boundary direction) to cover the practical contact area of the fingers.

Intermediate fret wires are interpolated between the first and twelfth frets according to equal-tempered spacing.
The normalized interpolation parameter for the $k$-th fret is
\begin{equation}
t_k =
\frac{2^{-1/12} - 2^{-k/12}}
     {2^{-1/12} - 2^{-1}},
\label{eq:interpolate}
\end{equation}
where $t_1 = 0$ and $t_{12} = 1$.
This parameter linearly interpolates each fret-wire position along the upper and lower boundaries of $P$.

\subsubsection{Hand landmark extraction and finger relabeling}

The detected hand region is cropped with a margin ratio of 0.3 and enlarged by a factor of 1.5 before landmark estimation.
A hand-landmark estimator returns 21 landmarks, which are transformed back into the original-frame coordinate system.
The thumb is removed using an appearance-based heuristic around distal landmarks, and the remaining four fingers are sorted by horizontal image position and relabeled as index, middle, ring, and pinky.
This relabeling assumes a fixed camera orientation in which the horizontal ordering of fingers is consistent; the current evaluation uses a single fixed-viewpoint recording setup.

\subsubsection{Candidate-point generation, barre-aware handling, and frame-wise fret estimation}

Using the fingertip alone is often unstable because the actual contact area may lie between anatomical landmarks.
The method therefore evaluates multiple candidate points along each finger.
Let $\boldsymbol{p}_{TIP}$, $\boldsymbol{p}_{DIP}$, $\boldsymbol{p}_{PIP}$, and $\boldsymbol{p}_{MCP}$ denote the fingertip, DIP, PIP, and MCP landmarks, respectively.
A candidate point is obtained by piecewise linear interpolation along the chain TIP--DIP--PIP--MCP, parameterized by $n \in [0,3]$:

\begin{equation}
\boldsymbol{q}(n)=
\begin{cases}
(1-n) \boldsymbol{p}_{TIP} + n \boldsymbol{p}_{DIP}, & 0 \le n \le 1,\\
(2-n) \boldsymbol{p}_{DIP} + (n{-}1) \boldsymbol{p}_{PIP}, & 1 < n \le 2,\\
(3-n) \boldsymbol{p}_{PIP} + (n{-}2) \boldsymbol{p}_{MCP}, & 2 < n \le 3.
\end{cases}
\label{eq:qofn}
\end{equation}

For barre chords, the candidate range for the index finger is extended toward the proximal side ($n > 2$).
Barre posture is detected when at least three of the PIP, DIP, and TIP landmarks of the index finger lie within the fretboard polygon $P$ (with a tolerance of 2 [px]) and the angle between the finger axis (PIP to TIP) and the upper fretboard boundary is within $20^{\circ}$ of perpendicular.

For each candidate point $\boldsymbol{q}_{i,t}(n)$, the pressed fret is determined as the nearest fret wire on the body side of the candidate point.
Specifically, let $d_s(\boldsymbol{q}, \ell_k)$ denote the signed distance from point $\boldsymbol{q}$ to the $k$-th fret wire $\ell_k$, where a positive sign indicates the body side (toward higher frets).
The frame-wise fret estimate is
\begin{equation}
\hat{f}^{(n)}_{i,t}
=
\arg\min_{k:\, d_s(q_{i,t}(n), \ell_k) > 0}
d_s(q_{i,t}(n), \ell_k),
\label{eq:framefret}
\end{equation}
where $i$ is the finger index and $t$ is the frame index.
If a candidate point lies outside $P$ by more than 3 [px], it is treated as invalid and excluded from later aggregation.

\subsection{Hierarchical Representative-Point Selection and Event-Level Fusion}
\label{subsec:hybrid}

Representative-point selection is organized hierarchically.
The method first applies fixed priors and invokes adaptive search only when the fixed-prior branch does not return a valid estimate.

\subsubsection{Fixed priors}
For each finger $i$, a development-set prior $n_i^{\dagger}$ is determined as the candidate $n$ that maximizes accuracy on development data.
These priors serve as the primary representative points during inference.

\subsubsection{Adaptive fallback branch}
When the fixed branch yields no valid event-level prediction for a given finger and event, an adaptive branch evaluates all candidates in the event window.
Each candidate $n$ is scored as
\begin{equation}
S(n) = \sum_{t \in W_m} c_{i,t}(n) \;-\; \lambda \sigma_{i}(n) \;-\; \eta M_{i}(n),
\label{eq:adaptive_score}
\end{equation}
where $c_{i,t}(n)$ is the detection confidence for finger $i$ at frame $t$ with candidate $n$, $\sigma_{i}(n)$ is the temporal instability (standard deviation of frame-wise fret estimates across the event window), $M_{i}(n)$ is the number of frames in which the candidate point is invalid, and $\lambda$ and $\eta$ are penalty weights.
The frame-wise confidence $c_{i,t}(n)$ is a weighted combination of the YOLO detection confidences for the three anchor regions, the MediaPipe detection status, the proximity of the candidate point to the nearest fret wire, and its position relative to the fretboard polygon.
The candidate with the highest score is selected as the fallback representative point.

\subsubsection{Temporal smoothing and event-level fusion}
After selecting the representative point, the frame-wise estimates are stabilized by local confidence-aware smoothing: for each frame, a weighted vote over neighboring frames within radius $r$ is computed, with weights decaying by a factor $\gamma$ per frame distance.
The event-level fret estimate is then obtained as the confidence-weighted mode over the smoothed sequence.

\subsubsection{Hierarchical hybrid decision}
The fixed branch is evaluated first for each finger and event.
If it produces at least one valid frame-wise estimate within the event window, those estimates are smoothed and fused to form the event-level output.
Otherwise, the adaptive branch selects a fallback representative point, and the resulting frame-wise estimates are smoothed and fused in the same way.
This design preserves the reliability of the fixed priors while recovering missing cases through adaptive search.

\section{Performance Evaluation}
\label{sec:eval}

\subsection{Experimental Implementation}
\label{subsec:implementation}

This section evaluates the proposed method under a controlled fixed-viewpoint setting.
The evaluation uses the same annotated subset for two comparisons.
The first compares representative-point selection strategies under the same audio-guided event windows.
The second compares event-level aggregation strategies within those windows.
Using the same subset avoids changes in results caused by different videos or annotation coverage.

The input was a guitar performance video recorded from a fixed viewpoint.
Video frames were extracted at 5 [FPS] after excluding the fade-out tail, yielding 1,610 analysis frames.
Audio-guided event localization was applied using an onset-strength envelope with a sampling rate of 22,050 [Hz], a hop length of 512 [samples], a relative threshold of $\delta = 0.2$, a minimum onset interval of 0.25 [s], and an event-window margin of $\Delta = 0.2$ [s].
This process produced 165 candidate playing events.
At the 5 [FPS] extraction rate, each $\pm 0.2$ [s] event window contains at most two extracted frames, giving $165 \times 2 = 330$ frames in total.
The visual branch produced valid hand-landmark estimates for 317 of these 330 frames (96.1\%); MediaPipe failed on the remaining 13 frames (3.9\%).

For the visual branch, YOLOv8 was trained on manually annotated frames from performance recordings that were separate from the evaluation video.
Rotation, brightness, and blur augmentation were used during training.
The detector confidence threshold was set to 0.3 for the first fret, the twelfth fret, and the hand region.
The hand region was cropped with a margin ratio of 0.3 and enlarged by a factor of 1.5 before applying MediaPipe Hands with static image mode and a minimum detection confidence of 0.5.

Candidate positions along each finger were discretized into 11 [samples] for ordinary cases ($n \in [0, 2]$) and five additional proximal samples for barre-detected index fingers ($n \in (2, 3]$).
The fixed priors were selected on a development subset that did not overlap with the evaluation subset.
The selected values were index $= 1.3$, middle $= 0.7$, ring $= 1.1$, and pinky $= 0.0$.
For the adaptive branch, the penalty weights were $\lambda = 0.4$ and $\eta = 0.2$; the smoothing radius was $r = 1$, and the temporal decay factor was $\gamma = 0.8$.

\subsection{Evaluation Protocol}
\label{subsec:protocol}

The evaluation subset consisted of 43 playing events with 146 annotated finger instances.
Each annotation specifies the fret pressed by a visible finger at the corresponding event; invisible or excluded cases were not counted.
The development subset used to select the fixed priors and the evaluation subset were disjoint, and no event appeared in both subsets.
All comparisons in this section use the same evaluation subset so that differences in the reported results reflect the compared estimation settings rather than differences in annotation coverage.

The representative-point comparison included four settings.
The global fixed setting uses a single representative point ($n = 1.1$) for all fingers.
This setting can be viewed as a prior-inspired internal baseline, but it is not a full reproduction of the preliminary system in \cite{nakayama2025dcc}, because all experiments in this paper use the same audio-guided event windows and current detection pipeline.
The fixed-prior setting uses separate priors for index, middle, ring, and pinky.
The fully adaptive setting applies adaptive representative-point search to every event and finger.
The hierarchical hybrid first applies the fixed-prior branch and invokes adaptive search only when the fixed branch returns no valid estimate.

The event-level ablation included four configurations.
The single-frame setting uses only the primary event frame.
The simple-vote setting aggregates all valid frame-wise estimates in the event window by majority vote.
The confidence-weighted fusion setting uses the fixed priors and weights frame-wise estimates by confidence during smoothing and fusion.
The hierarchical hybrid adds the adaptive fallback mechanism to the confidence-weighted event-level pipeline.

Four metrics were used.
Accuracy is the proportion of correct predictions among all 146 annotated finger instances, where a missing prediction is counted as incorrect.
Coverage is the proportion of annotated instances for which the method returns a non-empty prediction.
Mean absolute fret error (MAE) is computed only over instances with a non-empty prediction.
Event exact match (EEM) is the proportion of events for which all annotated fingers are predicted correctly.

\subsection{Results}
\label{subsec:results}

The representative-point strategy results are shown in Table \ref{tab:main_results}.
This table reports the effect of changing the representative-point selection strategy while keeping the event windows and visual processing branch fixed.

The event-level estimation ablation results are shown in Table \ref{tab:event_ablation}.
This table reports the effect of adding event-window aggregation, confidence-weighted fusion, and hierarchical fallback to single-frame estimation on the same evaluation subset.

Table \ref{tab:hybrid_by_finger} reports the final model's results by finger.
In addition to the tabulated metrics, the adaptive fallback branch was invoked for 37 event--finger pairs across all 165 candidate events, corresponding to 5.6\% of the 660 possible event--finger pairs.
Within the annotated subset, seven fallback cases were included in the evaluation, and each of them produced a correct estimate after fallback.

\section{Discussion}
\label{sec:discussion}
\subsection{Representative Point Selection and Event-Level Fusion}
The evaluation gives two main findings.
First, representative point selection should balance reliability and coverage.
The fixed-prior setting is reliable when its representative point is valid, whereas the fully adaptive setting covers more cases but is more sensitive to landmark jitter, confidence noise, and small geometric shifts.
The hierarchical hybrid reduces this trade-off by using fixed priors as the default and invoking adaptive search only when the fixed-prior branch fails.
This supports using adaptive search as a fallback rather than as the primary estimator in the current fixed-viewpoint setting.

Second, event-level processing stabilizes frame-wise visual estimates.
Single-frame estimation is vulnerable to blur, partial occlusion, and small pose changes.
Window-level aggregation uses the temporal context around each detected onset, and confidence-weighted fusion reduces the influence of unreliable frames.
The hierarchical fallback then recovers cases in which the fixed representative point is invalid.
The results suggest that the final model benefits from the combination of event-window aggregation, confidence-aware fusion, and fallback selection.

\subsection{Audio Guidance and Finger-Specific Behavior}
The audio branch serves as an event-localization module rather than a direct fret estimator.
It defines time windows that are likely to contain stable fretting configurations, and the visual branch estimates fret positions within those windows.
This design keeps the output visually interpretable while still using audio to select relevant moments.

The results by finger indicate that the ring finger remains the most difficult case.
A likely reason is that neighboring fingers often overlap, making the contact point ambiguous in image space.
The ablation results suggest that multi-frame aggregation and fallback selection are especially useful in this case.

\begin{table}[t!]
\centering
\caption{Representative-point strategy comparison on the evaluation subset.}
\label{tab:main_results}
\footnotesize
\begin{tabular}{lcccc}
\hline
\textbf{Method} & \textbf{Accuracy} & \textbf{Coverage} & \textbf{MAE} & \textbf{EEM} \\
\hline
Global fixed ($n{=}1.1$) & 0.836 & 0.932 & 0.103 & 0.581 \\
Fixed priors & 0.870 & 0.945 & 0.080 & 0.605 \\
Fully adaptive & 0.836 & \textbf{0.993} & 0.159 & 0.512 \\
\textbf{Hier.\ hybrid} & \textbf{0.918} & \textbf{0.993} & \textbf{0.076} & \textbf{0.744} \\
\hline
\end{tabular}
\end{table}

\begin{table}[t!]
\centering
\caption{Event-level estimation ablation on the matched subset.}
\label{tab:event_ablation}
\footnotesize
\resizebox{\columnwidth}{!}{%
\begin{tabular}{lcccc}
\hline
\textbf{Method} & \textbf{Accuracy} & \textbf{Coverage} & \textbf{MAE} & \textbf{EEM} \\
\hline
Single frame (primary frame) & 0.815 & 0.918 & 0.112 & 0.442 \\
Window + simple vote & 0.836 & 0.945 & 0.116 & 0.512 \\
Window + conf.-weighted fusion & 0.870 & 0.945 & 0.080 & 0.605 \\
\textbf{Hier.\ hybrid} & \textbf{0.918} & \textbf{0.993} & \textbf{0.076} & \textbf{0.744} \\
\hline
\end{tabular}%
}
\end{table}

\begin{table}[t!]
\centering
\caption{Performance by finger for the hierarchical hybrid.}
\label{tab:hybrid_by_finger}
\footnotesize
\begin{tabular}{lcccc}
\hline
\textbf{Finger} & \textbf{Accuracy} & \textbf{Coverage} & \textbf{MAE} & $\bm{N}$ \\
\hline
Index  & 0.930 & 1.000 & 0.070 & 43 \\
Middle & 0.953 & 0.977 & 0.024 & 43 \\
Ring   & 0.816 & 1.000 & 0.184 & 38 \\
Pinky  & 1.000 & 1.000 & 0.000 & 22 \\
\hline
\end{tabular}
\vspace{1mm}

{\scriptsize $N$: number of annotated finger instances.}
\end{table}

\subsection{Limitations}
This study has several limitations regarding data diversity and external validity.
First, the evaluation used a single video under a fixed setup and lacks external validation.
The system's robustness to diverse environments---such as multiple players, guitar types(shapes and neck widths), and viewpoints---remains unaddressed.
Second, because the evaluation set is small, the reported metrics have non-negligible uncertainty.
For the final method, the Wilson 95\% confidence intervals are approximately 0.862–0.952 for accuracy, 0.962–0.999 for coverage, and 0.598–0.851 for event exact match.
Moreover, single additional errors change EEM by 2.3 percentage points(1/43) and accuracy by 0.68 percentage points(1/146).
These intervals and sensitivities show that the results provide preliminar evidence under a controlled setting.
Third, current event windows are short, containing at most two frames at 5 [FPS].
Although sufficient to evaluate event-level aggregation, higher frame rates or wider windows may provide more reliable temporal evidence.
However, small differences between the corrected geometry and manual annotations might still affect borderline cases.

\section{Conclusion}
\label{sec:conclusion}
This study presented an audio-guided hierarchical hybrid method for fretting-position estimation from guitar-performance video.
The method constructs a geometry model of the visible fretboard, extracts hand landmarks, and assigns fret positions by matching landmark-derived candidate points to interpolated fret wires.
On 43 annotated events with 146 annotated finger instances, the hierarchical hybrid achieved 0.918 accuracy, 0.993 coverage, 0.076 MAE, and 0.744 EEM.
Compared to the fixed-prior baseline, it improved accuracy and coverage by 4.8 percentage points, and EEM by 14.0 percentage points.
The ablation study showed that event-level processing increased EEM from 0.442 to 0.744.
These results confirm that our integrated pipeline stabilizes visual fret estimation.
We will evaluate the method on more videos, viewpoints, players, and songs in the future.
We will also examine higher frames rates for temporal fusion and explore vision-based segment selection.

\section*{Acknowledgment}
This work was supported by JSPS KAKENHI Grant Numbers JP25K15077, JP26H02551, JP26K14993, JP26K14805, and HAYAO NAKAYAMA Foundation for Science \& Technology and Culture.

\end{document}